\documentclass[11pt,journal,onecolumn]{IEEEtran}

\usepackage[utf8]{inputenc}
\usepackage{amsmath,amssymb,amsfonts,amsthm}
\usepackage{geometry}
\usepackage{tikz}
\usetikzlibrary{arrows,positioning}
\usepackage{hyperref}
\usepackage{booktabs}

\newtheorem{theorem}{Theorem}
\newtheorem{definition}{Definition}
\newtheorem{axiom}{Axiom}

\newtheorem{conjecture}{Conjecture}
\newtheorem{corollary}{Corollary}
\newtheorem{remark}{Remark}

\newcommand{\U}{\mathcal{U}}
\newcommand{\B}{\mathbb{B}^*}
\newcommand{\M}{\mathcal{M}}
\newcommand{\Kctx}[1]{K_{\U}(#1\,|\,\M)}
\newcommand{\Kfree}{K_{\mathrm{free}}}
\newcommand{\Z}{\mathcal{Z}}
\newcommand{\Pcg}{P_{\Pi}}
\newcommand{\TV}{d_{\mathrm{TV}}}

\title{Algorithmic Free Complexity: A Conditional Log-Partition Framework for Coarse-Grained Computational State Spaces}
\author{R.J. Dikken,\\
Peutz B.V., The Netherlands\\
\href{mailto:your.name@domain.com}{r.dikken@peutz.nl}}
\date{\today}

\begin{document}

\maketitle

\begin{abstract}
The mathematical structure underlying thermodynamic free energy is not restricted to physical energy, but arises more generally from the logarithm of a weighted partition function. Extending this principle to discrete computational state spaces, we introduce Algorithmic Free Complexity ($\Kfree$): an algorithmic analogue of Helmholtz free energy induced by a canonical ensemble weighted by model-relative prefix-free Kolmogorov complexity. The conditioning information represents the chosen state representation, coarse-graining, and modelling context. We establish foundational mathematical properties of $\Kfree$, including log-sum-exp identities, monotonicity, bounds, and computational-temperature asymptotes.

As a primary application, we show that if a coarse-grained microscopic dynamics admits an algorithmic canonical stationary distribution, then the statistical component of a macroscopic bottleneck flux admits an Arrhenius-like factorization,
\[
R_{A\to B} = \kappa\,2^{-\lambda\Delta\Kfree^\ddagger},
\]
where $\kappa$ is a dynamical transmission coefficient and $\Delta\Kfree^\ddagger$ is the free-complexity difference between a reactant basin and a transition bottleneck. When this difference is positive, it may be interpreted as a free-complexity barrier.

The theory is explicitly conditional: it does not assert that arbitrary reversible computational systems naturally generate algorithmic canonical stationary measures. Rather, it identifies the stationary-flux consequences of such measures if they are invariant under a specified coarse-grained dynamics. We also clarify the distinction between the true projected microscopic process and the Markov kernel induced by fibre sampling. Finally, we address the practical challenge of uncomputability by introducing time-bounded Kolmogorov complexity and compression-based complexity proxies. We formulate an Algorithmic Thermalization Conjecture as an open research direction for identifying classes of reversible, coarse-grained computational systems whose induced macroscopic dynamics admit approximately algorithmic canonical stationary measures.
\end{abstract}

\section{Introduction}

In classical statistical mechanics, the Helmholtz free energy
\[
F = U - TS
\]
serves as a central thermodynamic potential, governing equilibrium state weights and influencing transition rates between macroscopic basins. In its physical setting, free energy is tied to energy, temperature, and entropy. However, its formal structure as a negative temperature-scaled logarithm of a partition function is more general:
\[
F = -k_B T\log Z.
\]

In this work, we abstract this log-partition structure beyond physical energy. We show that an analogous potential can be constructed on discrete computational state spaces whenever states are assigned meaningful accessibility weights. Here, the relevant weighting is algorithmic: states are weighted according to their prefix-free Kolmogorov complexity relative to a specified modelling context.

To achieve this, we introduce \emph{Algorithmic Free Complexity} ($\Kfree$), which acts as a computational analogue of Helmholtz free energy. The traditional dimensionless energetic quantity $E/k_B T$ is replaced by
\[
\lambda K_{\U}(x\,|\,\M),
\]
where $K_{\U}(x\,|\,\M)$ is the prefix-free Kolmogorov complexity of a macrostate $x$ relative to a reference universal prefix-free Turing machine $\U$ and conditioned on a modelling context $\M$. The context $\M$ may include the state representation, the coarse-graining map, the chosen symbolic encoding, background model information, and other shared conventions. The parameter $\lambda>0$ is an algorithmic inverse temperature.

The main objective of this paper is twofold. First, we define and analyze $\Kfree$ as a rigorous log-partition potential on finite computational state spaces. Second, we show that if the coarse-grained dynamics of a reversible microscopic system admit the corresponding algorithmic canonical measure as a stationary distribution, then the normalized reactive flux from a reactant basin to a product basin through a transition bottleneck contains an exponential factor governed by a free-complexity difference:
\[
R_{A\to B} = \kappa\cdot 2^{-\lambda\Delta\Kfree^\ddagger}.
\]
The dynamical coefficient $\kappa$ captures system-specific crossing probabilities and recrossing effects, while the exponential factor is determined by the relative algorithmic free complexity of the transition bottleneck and the reactant basin.

The present framework is related to, but distinct from, several existing lines of work. The use of algorithmic complexity as a quantitative descriptor of structure connects to algorithmic statistics \cite{Gacs2001}, effective complexity \cite{GellMann1996}, and algorithmic probability ideas originating in Levin's work \cite{Levin1974}. The weighting scheme employed here, based on factors of the form $2^{-\lambda\Kctx{x}}$, is therefore not itself new. Likewise, the log-partition construction developed here is formally analogous to thermodynamic formalism in statistical mechanics \cite{Ruelle2004} and to Gibbsian equilibrium constructions arising in symbolic dynamics and ergodic theory \cite{Bowen2008}. However, unlike these frameworks, the present work does not derive equilibrium measures from an underlying dynamical potential. Instead, it studies finite coarse-grained computational state spaces and examines the consequences of assuming that an algorithmic-canonical measure is stationary under a specified induced macroscopic dynamics.

In addition, the factorization of normalized bottleneck fluxes is inspired by the structural form of transition-state and transition-path theories \cite{VandenEijnden2006}. The resulting factorization should not be interpreted as a derivation of physical reaction rates from energetic barriers. Rather, it provides a conditional decomposition of stationary bottleneck fluxes into a dynamical transmission coefficient and an exponential term determined by a free-complexity difference. Accordingly, the principal contribution of the present work is not the introduction of algorithmic partition functions per se, but their application to finite coarse-grained computational state spaces together with a flux-factorization theorem that follows from algorithmic-canonical stationarity. The separate dynamical question of when such stationary measures arise from reversible microscopic systems is formulated as the Algorithmic Thermalization Conjecture.

It is important to emphasize the conditional nature of the present theory. The results below identify consequences of algorithmic-canonical stationarity but do not derive its emergence from microscopic reversible dynamics.

\section{Mathematical Setup and Phase Space Geometry}

Let $\U$ be a reference universal prefix-free Turing machine, and let
\[
\B=\{0,1\}^*
\]
denote the set of all finite binary strings. The prefix-free Kolmogorov complexity of a string $x\in\B$ relative to $\U$ and conditioned on a modelling context $\M$ is denoted by
\[
\Kctx{x}.
\]
The special case of absolute complexity is recovered by taking $\M$ to be empty. The use of conditional Kolmogorov complexity follows standard treatments in algorithmic information theory and is often more appropriate than absolute complexity when a common modelling context is shared across all states \cite{LiVitanyi2008}. Related connections between algorithmic information and thermodynamic concepts have been explored by Chaitin \cite{Chaitin2009} and by Tadaki, who introduced statistical-mechanical analogues of partition functions, temperature, and thermodynamic potentials within algorithmic information theory \cite{Tadaki2002,Tadaki2010}. Whereas algorithmic thermodynamics studies thermodynamic quantities associated with description-based ensembles, the present work focuses on coarse-grained computational state spaces and the consequences of algorithmic-canonical stationarity for macroscopic transition kinetics.

To model a system containing both deterministic microscopic dynamics and observable macroscopic transitions, we use a coarse-graining framework.

\begin{enumerate}
    \item \textbf{Microscopic state space.}
    The microscopic state space $\Gamma\subset\B$ is a finite set of complete microstate configurations, with
    \[
    2\leq |\Gamma|<\infty.
    \]

    \item \textbf{Microscopic dynamics.}
    The microscopic dynamics is a bijection
    \[
    F:\Gamma\to\Gamma,
    \]
    representing exact reversible deterministic evolution. The study of reversible computation has a long history within the thermodynamics of computation. Following Landauer's analysis of logical irreversibility \cite{Landauer1961}, Bennett showed that computation can in principle be performed using logically reversible dynamical systems \cite{Bennett1973}.

    \item \textbf{Projection map.}
    The projection map
    \[
    \Pi:\Gamma\to\Omega
    \]
    is a surjective coarse-graining operator mapping each microscopic state $z\in\Gamma$ to an observable macroscopic state
    \[
    x=\Pi(z)\in\Omega\subset\B.
    \]
    This projection discards microscopic details such as hidden phase variables, high-frequency degrees of freedom, or reservoir-like information.
\end{enumerate}

The macroscopic state space $\Omega$ is partitioned into three disjoint non-empty regions:
\[
\Omega=A\cup B\cup\ddagger,
\]
where $A\subset\Omega$ is the reactant basin, $B\subset\Omega$ is the product basin, and $\ddagger\subset\Omega$ is the transition bottleneck.

Because $\Pi$ is lossy, Kolmogorov complexity is evaluated on observable macrostates $x\in\Omega$, not on full microscopic states $z\in\Gamma$. Thus, although the reversible map $F$ preserves microscopic information, the projected macroscopic complexity
\[
K_{\U}(\Pi(z)\,|\,\M)
\]
may vary along a microscopic trajectory.

\begin{figure}[h!]
\centering
\begin{tikzpicture}[node distance=2.5cm, auto, >=stealth, thick]
    \node[draw, rectangle, minimum width=3.5cm, minimum height=1.2cm, align=center] (A) {Reactant Basin ($A$)\\ $x_1,x_2,\dots,x_i$};
    \node[draw, rectangle, minimum width=2.5cm, minimum height=1.2cm, align=center, right of=A, node distance=4.5cm] (D) {Bottleneck ($\ddagger$)\\ $y_1,\dots,y_j$};
    \node[draw, rectangle, minimum width=3.5cm, minimum height=1.2cm, align=center, right of=D, node distance=4.0cm] (B) {Product Basin ($B$)\\ $z_1,z_2,\dots,z_k$};

    \draw[->, double, line width=0.8pt] (A) -- (D);
    \draw[->, double, line width=0.8pt] (D) -- (B);
\end{tikzpicture}
\caption{Partitioning of the coarse-grained state space $\Omega$ into reactant, bottleneck, and product regions.}
\end{figure}
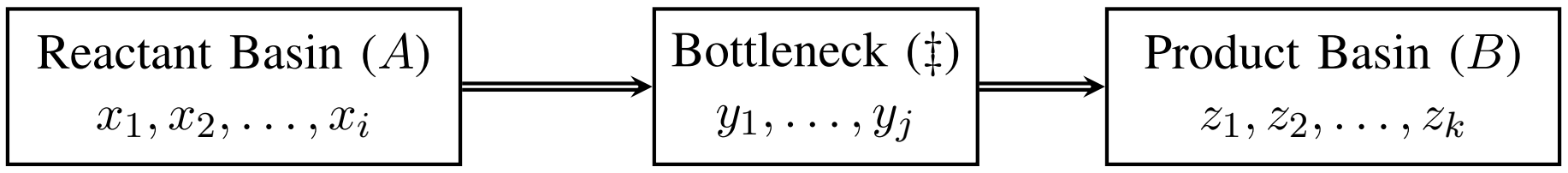

\section{Axiomatization and Dynamical Genesis}

\subsection{Algorithmic Canonical Ensemble}

\begin{definition}[Algorithmic Canonical Ensemble]
For a fixed algorithmic inverse temperature $\lambda>0$, the algorithmic canonical ensemble on $\Omega$ is the probability measure $\mu_\lambda$ defined by
\[
\mu_\lambda(x) = \frac{2^{-\lambda\Kctx{x}}}{\Z(\Omega;\lambda)}, \qquad x\in\Omega,
\]
where
\[
\Z(\Omega;\lambda) = \sum_{y\in\Omega}2^{-\lambda\Kctx{y}}.
\]
Because $\Omega$ is finite, $\Z(\Omega;\lambda)$ is finite and strictly positive for all finite $\lambda$.
\end{definition}

\subsection{Interpretation of the Algorithmic Temperature}

The parameter $\lambda>0$ plays the role of an algorithmic inverse temperature. Since $\Kctx{x}$ is measured in bits, the product $\lambda\Kctx{x}$ is dimensionless and $\lambda$ is dimensionless in the present convention. Equivalently, one may regard $\lambda^{-1}$ as setting the scale at which description-length differences are thermodynamically resolved.

There are several possible interpretations of $\lambda$. In the maximum-entropy construction below, $\lambda$ appears as the Lagrange multiplier associated with a fixed
expected complexity constraint. In empirical applications, it may be treated as a parameter fitted from stationary occupancies or transition statistics. In a successful dynamical theory, it could emerge from the microscopic dynamics and the chosen coarse-graining. The present work does not assume that these interpretations coincide.

\subsection{Projected Macroscopic Dynamics}

Since $F$ acts on microscopic states and not directly on macrostates, a deterministic map on $\Omega$ need not exist. Moreover, the true projected process
\[
\Pi(z_0),\Pi(Fz_0),\Pi(F^2z_0),\dots
\]
need not be Markovian, since hidden microscopic variables may retain memory. To obtain a Markovian coarse-grained description, we introduce a transition kernel induced by $F$, $\Pi$, and a specified conditional sampling measure on each fibre.

For each $x \in \Omega$, define the fibre
\[
\Gamma_x = \{z\in\Gamma : \Pi(z)=x\},
\]
that is, the set of all microscopic states that are indistinguishable at the macroscopic level and project to the same observable macrostate $x$. Let $\eta_x$ be a conditional sampling measure on $\Gamma_x$. A natural choice in the finite setting is the uniform distribution on $\Gamma_x$, but other physically motivated conditional measures may also be used.

\begin{definition}[Coarse-Grained Transition Kernel]
The coarse-grained transition kernel induced by $(\Gamma,F,\Pi)$ and the fibre measures $\{\eta_x\}_{x\in\Omega}$ is
\[
\Pcg(x,y) = \sum_{z\in\Gamma_x} \eta_x(z)\, \mathbf{1}_{\{\Pi(Fz)=y\}}, \qquad x,y\in\Omega.
\]
For each $x\in\Omega$, $\Pcg(x,\cdot)$ is a probability distribution on $\Omega$.
\end{definition}

\begin{remark}[Status of the Fibre Measures]
The kernel $\Pcg$ is a reconstructed Markovian coarse-grained dynamics. It need not coincide exactly with the true projected deterministic process unless the fibre measures $\eta_x$ represent the conditional microscopic distribution generated by the long-time dynamics given the macrostate $x$. In applications, a compatibility condition of the approximate form
\[
\eta_x(z) \approx \Pr(z_t=z\,|\,\Pi(z_t)=x)
\]
under the relevant stationary microscopic process is required if $\Pcg$ is to describe the observed projected dynamics rather than an auxiliary Markov model.
\end{remark}

\begin{axiom}[Stationary Macroscopic Distribution]
The time-averaged projected distribution of the microscopic dynamics converges weakly to the algorithmic canonical ensemble:
\[
\lim_{T\to\infty} \frac{1}{T} \sum_{t=0}^{T-1} \delta_{\Pi(F^t(z_0))} \rightharpoonup \mu_\lambda,
\]
for typical initial microstates $z_0\in\Gamma$.
\end{axiom}

\begin{axiom}[Invariance under Coarse-Grained Dynamics]
The algorithmic canonical ensemble is invariant under the coarse-grained transition kernel:
\[
\mu_\lambda(y) = \sum_{x\in\Omega} \mu_\lambda(x)\Pcg(x,y), \qquad y\in\Omega.
\]
Equivalently, for every subset $S\subseteq\Omega$,
\[
\mu_\lambda(S) = \sum_{x\in\Omega} \mu_\lambda(x)\Pcg(x,S),
\]
where
\[
\Pcg(x,S) = \sum_{y\in S}\Pcg(x,y).
\]
\end{axiom}

Axiom 1 is an ergodic-type assumption about typical microscopic trajectories. Axiom 2 is a stationarity assumption at the level of the induced macroscopic kernel. Neither axiom is automatic for arbitrary reversible deterministic systems. The purpose of the present work is not to derive these assumptions from first principles, but rather to analyze their consequences when they hold. A constructive toy model presented below demonstrates that the assumptions are nonempty and can be realized
within an explicit reversible coarse-grained system. Determining broader classes of systems for which these assumptions arise naturally, or even approximately, remains the central dynamical problem of the theory and is formulated later as the Algorithmic Thermalization Conjecture.

\subsection{Maximum-Entropy Motivation}

The algorithmic canonical distribution has a variational interpretation. Let $\mathcal{P}(\Omega)$ be the space of probability distributions on $\Omega$. Consider the problem of maximizing Shannon entropy
\[
H(p) = -\sum_{x\in\Omega}p(x)\log_2p(x)
\]
subject to the constraints
\[
\sum_{x\in\Omega}p(x)=1, \qquad \sum_{x\in\Omega}p(x)\Kctx{x}=\bar K.
\]
The Lagrangian is
\[
\mathcal{L} = -\sum_{x\in\Omega}p(x)\log_2p(x) - \beta \left( \sum_{x\in\Omega}p(x)\Kctx{x}-\bar K \right) - \gamma \left( \sum_{x\in\Omega}p(x)-1 \right).
\]
Taking the derivative with respect to $p(x)$ gives

\[
\frac{\partial \mathcal{L}}{\partial p(x)} = -\frac{\ln p(x)+1}{\ln 2} -\beta\Kctx{x} -\gamma.
\]
Setting the derivative equal to zero yields
\[
-\frac{\ln p(x)+1}{\ln 2} -\beta\Kctx{x} -\gamma = 0.
\]
Multiplying by $\ln 2$ and rearranging gives
\[
\ln p(x) = -1 -(\ln 2)\beta\Kctx{x} -(\ln 2)\gamma.
\]
Exponentiating,
\[
p(x) = e^{-1-(\ln 2)\gamma} \,2^{-\beta\Kctx{x}}.
\]
The prefactor is independent of $x$ and is absorbed into the normalization constant. Therefore
\[
p(x)\propto 2^{-\beta\Kctx{x}}.
\]
Renaming $\beta$ as $\lambda$ and normalizing gives
\[
p(x) = \frac{2^{-\lambda\Kctx{x}}}{\sum_{y\in\Omega}2^{-\lambda\Kctx{y}}}.
\]

Thus, the algorithmic canonical ensemble is the maximum-entropy distribution subject to a fixed expected description-length constraint. This variational argument motivates the ensemble, but does not by itself prove that a given microscopic system dynamically converges to it.

\subsection{Reference Machine and Representation Dependence}

Kolmogorov complexity depends on the choice of the reference universal prefix-free Turing machine $\U$. If $\U$ and $\U'$ are two universal prefix-free machines, then the invariance theorem gives
\[
|K_{\U}(x\,|\,\M)-K_{\U'}(x\,|\,\M)| \leq c_{\U,\U'}
\]
for a constant $c_{\U,\U'}$ independent of $x$. Consequently, the canonical weights associated with two machines differ by multiplicative factors bounded by constants of the form $2^{\pm\lambda c_{\U,\U'}}$.

For asymptotic questions this additive ambiguity is often negligible. For finite state spaces, however, the ambiguity can affect numerical values of partition functions, free-complexity differences, and fitted rates. The framework should therefore be understood relative to a fixed coding convention for representing macrostates.

The use of conditional complexity $K_{\U}(x\,|\,\M)$ makes this dependence explicit: the modelling context $\M$ contains the shared description of the state space, representation scheme, coarse-graining, and other background information. In empirical work using computable surrogates, this dependence is not merely formal: compressor choice, symbolization, resolution, preprocessing, and feature encoding all influence the effective complexity assigned to a state.

One practical interpretation is that the reference machine, representation, conditioning information, and compressor define a model class. Predictions should then be tested for robustness across reasonable coding schemes, or calibrated by absorbing representation-dependent constants into fitted quantities such as $\lambda$ or the dynamical prefactor $\kappa$ where appropriate.

\section{Algorithmic Free Complexity}

\begin{definition}[Algorithmic Free Complexity]
For any non-empty subset $S\subseteq\Omega$ and $\lambda>0$, the Algorithmic Free Complexity of $S$ is
\[
\Kfree(S;\lambda) = -\frac{1}{\lambda} \log_2 \Z(S;\lambda), 
\]
where
\[
\Z(S;\lambda) = \sum_{x\in S}2^{-\lambda\Kctx{x}}.
\]
Equivalently,
\[
\Z(S;\lambda) = 2^{-\lambda\Kfree(S;\lambda)}.
\]
\end{definition}

\subsection{Fundamental Properties}

\begin{theorem}[Log-Sum-Exp Identity]
For disjoint non-empty subsets $X,Y\subseteq\Omega$,
\[
\Kfree(X\cup Y;\lambda) = -\frac{1}{\lambda} \log_2 \left( 2^{-\lambda\Kfree(X;\lambda)} + 2^{-\lambda\Kfree(Y;\lambda)} \right).
\]
\end{theorem}

\begin{proof}
Since $X$ and $Y$ are disjoint,
\[
\Z(X\cup Y;\lambda) = \Z(X;\lambda)+\Z(Y;\lambda).
\]
Using $\Z(S;\lambda)=2^{-\lambda\Kfree(S;\lambda)}$ gives the result.
\end{proof}

\begin{theorem}[Bounds]
For every non-empty finite subset $S\subseteq\Omega$,
\[
\min_{x\in S}\Kctx{x} - \frac{\log_2|S|}{\lambda} \leq \Kfree(S;\lambda) \leq \min_{x\in S}\Kctx{x}.
\]
\end{theorem}

\begin{proof}
Let
\[
K_{\min} = \min_{x\in S}\Kctx{x}.
\]
Since every term in the partition function is positive,
\[
\Z(S;\lambda) \geq 2^{-\lambda K_{\min}}.
\]
Taking $-1/\lambda$ times the base-2 logarithm gives
\[
\Kfree(S;\lambda) \leq K_{\min}.
\]
Also, since $\Kctx{x}\geq K_{\min}$ for all $x\in S$,
\[
\Z(S;\lambda) \leq |S|\,2^{-\lambda K_{\min}}.
\]
Taking $-1/\lambda$ times the base-2 logarithm gives
\[
\Kfree(S;\lambda) \geq K_{\min} - \frac{\log_2|S|}{\lambda}.
\]
\end{proof}

\begin{theorem}[Monotonicity in Basin Size]
Let $X$ and $Y$ be disjoint non-empty subsets of $\Omega$. Then
\[
\Kfree(X\cup Y;\lambda) < \min\left( \Kfree(X;\lambda), \Kfree(Y;\lambda) \right).
\]
More generally, if $S_1\subseteq S_2$, then
\[
\Kfree(S_2;\lambda) \leq \Kfree(S_1;\lambda).
\]
\end{theorem}

\begin{proof}
For disjoint non-empty $X$ and $Y$,
\[
\Z(X\cup Y;\lambda) = \Z(X;\lambda)+\Z(Y;\lambda) > \Z(X;\lambda),
\]
and similarly
\[
\Z(X\cup Y;\lambda) > \Z(Y;\lambda).
\]
Since $-\lambda^{-1}\log_2(\cdot)$ is strictly decreasing for $\lambda>0$,
\[
\Kfree(X\cup Y;\lambda) < \Kfree(X;\lambda)
\]
and likewise for $Y$.

For $S_1\subseteq S_2$,
\[
\Z(S_2;\lambda) \geq \Z(S_1;\lambda),
\]
which implies
\[
\Kfree(S_2;\lambda) \leq \Kfree(S_1;\lambda).
\]
\end{proof}

\begin{theorem}[Computational-Temperature Limits]
Let $S\subseteq\Omega$ be non-empty.

\begin{enumerate}
    \item Low computational temperature:
    \[
    \lim_{\lambda\to\infty}     \Kfree(S;\lambda)    =    \min_{x\in S}\Kctx{x}.
    \]

    \item High computational temperature:
    if $|S|>1$, then
    \[
    \lim_{\lambda\to0^+}    \Kfree(S;\lambda)    =    -\infty.
    \]
    More precisely,
    \[
    \Kfree(S;\lambda)    =    -\frac{\log_2|S|}{\lambda}    +    \frac{1}{|S|}    \sum_{x\in S}\Kctx{x}    +    O(\lambda)    \quad    \text{as }    \lambda\to0^+.
    \]
\end{enumerate}
\end{theorem}

\begin{proof}
Let
\[
K_{\min} = \min_{x\in S}\Kctx{x},
\]
and let $g(K_{\min})$ be the number of states in $S$ attaining this minimum. Then
\[
\Z(S;\lambda) = 2^{-\lambda K_{\min}} \left( g(K_{\min}) + \sum_{y:\Kctx{y}>K_{\min}} 2^{-\lambda(\Kctx{y}-K_{\min})} \right).
\]
Therefore
\[
\Kfree(S;\lambda) = K_{\min} - \frac{1}{\lambda} \log_2 \left( g(K_{\min}) + \sum_{y:\Kctx{y}>K_{\min}} 2^{-\lambda(\Kctx{y}-K_{\min})} \right).
\]
The logarithmic term remains bounded as $\lambda\to\infty$, so its prefactor $1/\lambda$ tends to zero. This proves the low-temperature limit.

For $\lambda\to0^+$,
\[
2^{-\lambda\Kctx{x}} = 1-\lambda(\ln2)\Kctx{x}+O(\lambda^2).
\]
Thus
\[
\Z(S;\lambda) = |S| \left( 1-\lambda(\ln2)\bar K_S+O(\lambda^2) \right),
\]
where
\[
\bar K_S = \frac{1}{|S|} \sum_{x\in S}\Kctx{x}.
\]
Taking the base-2 logarithm gives
\[
\log_2\Z(S;\lambda) = \log_2|S|-\lambda\bar K_S+O(\lambda^2).
\]
Multiplying by $-1/\lambda$ yields
\[
\Kfree(S;\lambda) = -\frac{\log_2|S|}{\lambda} + \bar K_S + O(\lambda).
\]
If $|S|>1$, the first term diverges to $-\infty$.
\end{proof}

\section{Toy Model of Dynamics: Prefix-Program Cylinders and Emergent Algorithmic Weights}

Before deriving the kinetic consequences of the framework, we show that the axioms are non-vacuous by constructing an explicit reversible microscopic system whose projected stationary distribution is algorithmically canonical. The construction is deliberately engineered to illustrate one mechanism by which algorithmic-canonical stationary weights can arise from a reversible microscopic dynamics under lossy coarse-graining. It is not intended to be generic or physically realistic, but rather to demonstrate that the assumptions underlying the stationary flux factorization theorem are mathematically realizable within an explicit finite system.

A direct construction in which the fibre size of each macrostate is chosen proportional to its algorithmic weight would be valid but largely prescriptive, since the desired stationary distribution would be built into the state-space design from the outset. To obtain a more representation-based mechanism, we instead assign prefix-free program descriptions to macrostates and represent microscopic states as fixed-length binary strings consisting of a valid prefix program followed by hidden padding bits. In this setting, shorter descriptions naturally correspond to larger cylinders of microscopic strings, where the cylinder associated with a prefix code $p_x$ consists of all fixed-length binary strings beginning with $p_x$. Longer descriptions correspond to smaller cylinders.

Under uniform reversible sampling of the microscopic state space, these cylinder multiplicities induce projected stationary weights proportional to the corresponding prefix-code weights. The resulting distribution is therefore exactly canonical with respect to the complexity proxy $C_{\M}(x)=\ell(x)$ and algorithmic-canonical relative to the chosen representation. Although the construction remains idealized and deliberately engineered, it illustrates how algorithmic weights can emerge from coding structure and hidden microscopic degrees of freedom, rather than from directly assigned macrostate multiplicities.

Let the macroscopic state space be
\[
\Omega = \{a_1,a_2,a_3,q,b_1,b_2,b_3\},
\]
with reactive decomposition
\[
A=\{a_1,a_2,a_3\}, \qquad \ddagger=\{q\}, \qquad B=\{b_1,b_2,b_3\}.
\]
Assign to each macrostate a prefix-free codeword $p_x$:
\[
\begin{array}{c|ccccccc}
x
&
a_1
&
a_2
&
a_3
&
q
&
b_1
&
b_2
&
b_3
\\
\hline
p_x
&
00
&
010
&
011
&
1000
&
10010
&
10011
&
101000
\\
\hline
\ell(x)=|p_x|
&
2
&
3
&
3
&
4
&
5
&
5
&
6
\end{array}
\]
No codeword in this set is the prefix of any other. In this toy model, the code length
\[
\ell(x)
\]
is used as a computable model-relative complexity proxy:
\[
C_{\M}(x)=\ell(x).
\]
For this illustrative construction, prefix-program length is used as a computable surrogate for algorithmic complexity. More general computable complexity proxies are discussed in Section~VI. The associated algorithmic weight is therefore
\[
w(x)=2^{-\ell(x)}.
\]

Fix a microscopic word length $L$ satisfying
\[
L\geq \max_{x\in\Omega}\ell(x).
\]
A microscopic state is a binary string of length $L$ whose initial prefix is one of the valid prefix programs $p_x$. The remaining bits are hidden padding degrees of freedom. Thus the microscopic state space is
\[
\Gamma = \{p_x r: x\in\Omega,\; r\in\{0,1\}^{L-\ell(x)} \}.
\]
The projection map decodes only the prefix program and discards the padding:
\[
\Pi(p_x r)=x.
\]
Consequently, the fibre $\Gamma_x$ consists precisely of the prefix cylinder generated by $p_x$, that is, all fixed-length microscopic strings beginning with the prefix code $p_x$. Its cardinality is therefore
\[
|\Gamma_x| = 2^{L-\ell(x)}.
\]
Hence
\[
|\Gamma_x| = 2^L2^{-\ell(x)} \propto 2^{-\ell(x)}.
\]
The multiplicity is therefore induced by the prefix-cylinder structure of the microscopic representation.

For the numerical example below we take
\[
L=10.
\]
The resulting fibre sizes are
\[
\begin{array}{c|ccccccc}
x
&
a_1
&
a_2
&
a_3
&
q
&
b_1
&
b_2
&
b_3
\\
\hline
|\Gamma_x|
&
256
&
128
&
128
&
64
&
32
&
32
&
16
\end{array}
\]
and hence
\[
|\Gamma| = \sum_{x\in\Omega}|\Gamma_x| = 656.
\]

To define reversible microscopic dynamics, choose a cyclic ordering
\[
\sigma_0,\sigma_1,\ldots,\sigma_{N-1}, \qquad N=|\Gamma|, 
\]
of all microscopic strings in $\Gamma$, and set
\[
F(\sigma_i) = \sigma_{i+1 \bmod N}.
\]
The map $F:\Gamma\to\Gamma$ is a bijection and therefore an exactly reversible deterministic microscopic dynamics. Since $F$ consists of a single cycle, every microscopic state is visited exactly once per period.

\begin{theorem}[Prefix-Cylinder Algorithmic Stationary Measure]
For the reversible microscopic system described above, the time-averaged projected distribution satisfies
\[
\hat\mu(x) = \lim_{T\to\infty} \frac{1}{T} \sum_{t=0}^{T-1} \mathbf{1}_{\{\Pi(F^t z_0)=x\}} = \frac{|\Gamma_x|}{|\Gamma|}
\]
for every initial microscopic state $z_0\in\Gamma$. Since
\[
|\Gamma_x| = 2^{L-\ell(x)},
\]
one obtains
\[
\hat\mu(x) = \frac{2^{-\ell(x)}}{ \sum_{y\in\Omega}2^{-\ell(y)} }.
\]
Thus, for $\lambda=1$ and complexity proxy $C_{\M}(x)=\ell(x)$, the projected stationary distribution is exactly the algorithmic canonical ensemble induced by the prefix-code representation.
\end{theorem}

\begin{proof}
Because $F$ is a single cycle on $\Gamma$, the invariant microscopic measure along every trajectory is uniform on $\Gamma$. The projected stationary probability of a macrostate $x$ is therefore the fraction of microscopic states whose prefix program decodes to $x$:
\[
\hat\mu(x) = \frac{|\Gamma_x|}{|\Gamma|}.
\]
For each codeword $p_x$ of length $\ell(x)$, there are exactly
\[
2^{L-\ell(x)}
\]
possible padding strings. Hence
\[
|\Gamma_x| = 2^{L-\ell(x)} = 2^L2^{-\ell(x)}.
\]
The common factor $2^L$ cancels under normalization, giving
\[
\hat\mu(x) = \frac{2^{-\ell(x)}}{ \sum_{y\in\Omega}2^{-\ell(y)} }.
\]
This is the canonical measure with complexity proxy $C_{\M}(x)=\ell(x)$ and $\lambda=1$.
\end{proof}

The significance of the construction is not the cycle dynamics itself, which merely provides uniform sampling of the microscopic state space, but the fact that the induced stationary weights originate from the prefix-cylinder geometry of the representation. The reversible cycle serves only as a simple mechanism for uniformly exploring the microscopic state space; the algorithmic-canonical weighting arises from the multiplicity structure generated by the prefix-free code.

The induced coarse-grained transition kernel is obtained by taking the fibre measure $\eta_x$ to be uniform over the prefix cylinder $\Gamma_x$:
\[
\eta_x(z)=\frac{1}{|\Gamma_x|}, \qquad z\in\Gamma_x. 
\]
Thus
\[
\Pcg(x,y) = \frac{1}{|\Gamma_x|} \# \{z\in\Gamma_x:\Pi(Fz)=y\}.
\]
Since the uniform microscopic measure is invariant under the bijection $F$, and since $\hat\mu$ is its projection, $\hat\mu$ is invariant under $\Pcg$.

\subsection{Simulation Setup}

The simulation explicitly constructs all microscopic strings in $\Gamma$ for $L=10$. Each macrostate $x$ is represented by a prefix codeword $p_x$, followed by all possible hidden padding strings of length $L-\ell(x)$. The reversible microscopic dynamics is implemented as the cyclic shift
\[
i\mapsto i+1 \pmod N.
\]
The projected trajectory is obtained by recording the decoded macrostate label of each microscopic string visited along the cycle.

A finite trajectory of length
\[
T=200000
\]
is generated. The empirical projected stationary distribution is estimated as
\[
\hat\mu_T(x) = \frac{1}{T} \sum_{t=0}^{T-1} \mathbf{1}_{\{\Pi(F^t z_0)=x\}}.
\]
This empirical distribution is compared with both the exact projected distribution
\[
\hat\mu(x)=\frac{|\Gamma_x|}{|\Gamma|}
\]
and the prefix-canonical distribution
\[
\mu_1(x) = \frac{2^{-\ell(x)}}{ \sum_{y\in\Omega}2^{-\ell(y)} }.
\]
Agreement is quantified by the total variation distance
\[
d_{\mathrm{TV}}(\nu,\mu) = \frac{1}{2} \sum_{x\in\Omega} |\nu(x)-\mu(x)|.
\]
which measures the maximal discrepancy between two probability distributions and vanishes if and only if the distributions are identical.

\subsection{Simulation Results}

For $L=10$, the microscopic state space contains
\[
N=656
\]
states. The exact projected stationary distribution agrees with the prefix-canonical distribution. The empirical distribution from a trajectory of length $T=200000$ is also close to the canonical distribution. The numerical values are shown in Table~\ref{tab:prefix_toy_stationary_distribution}.

\begin{table}[h!]
\centering
\caption{Stationary distributions in the prefix-program toy model.}
\label{tab:prefix_toy_stationary_distribution}
\begin{tabular}{c|ccccc}
\toprule
State
&
$p_x$
&
$\ell(x)$
&
$|\Gamma_x|$
&
$\hat\mu(x)$
&
$\hat\mu_T(x)$
\\
\midrule
$a_1$ & $00$     & 2 & 256 & 0.390244 & 0.39040 \\
$a_2$ & $010$    & 3 & 128 & 0.195122 & 0.19520 \\
$a_3$ & $011$    & 3 & 128 & 0.195122 & 0.19520 \\
$q$   & $1000$   & 4 & 64  & 0.097561 & 0.09760 \\
$b_1$ & $10010$  & 5 & 32  & 0.048780 & 0.04864 \\
$b_2$ & $10011$  & 5 & 32  & 0.048780 & 0.04864 \\
$b_3$ & $101000$ & 6 & 16  & 0.024390 & 0.02432 \\
\bottomrule
\end{tabular}
\end{table}

The exact total variation distance between the projected stationary distribution and the prefix-canonical distribution is
\[
d_{\mathrm{TV}}(\hat\mu,\mu_1) = 0.
\]
For the finite trajectory,
\[
d_{\mathrm{TV}}(\hat\mu_T,\mu_1) = 3.512195\times 10^{-4}.
\]
The small nonzero empirical deviation is a finite-time effect caused by truncating the trajectory before completing an exact integer number of periods. If $T$ is chosen as an integer multiple of $N=656$, the empirical distribution agrees with the canonical distribution up to numerical precision.

The induced coarse-grained transition kernel obtained from the cyclic microscopic ordering is
\[
\begin{array}{c|ccccccc}
\Pcg(x,y)
&
a_1
&
a_2
&
a_3
&
q
&
b_1
&
b_2
&
b_3
\\
\hline
a_1 & 0.9961 & 0.0039 & 0      & 0      & 0      & 0      & 0 \\
a_2 & 0      & 0.9922 & 0.0078 & 0      & 0      & 0      & 0 \\
a_3 & 0      & 0      & 0.9922 & 0.0078 & 0      & 0      & 0 \\
q   & 0      & 0      & 0      & 0.9844 & 0.0156 & 0      & 0 \\
b_1 & 0      & 0      & 0      & 0      & 0.9688 & 0.0312 & 0 \\
b_2 & 0      & 0      & 0      & 0      & 0      & 0.9688 & 0.0312 \\
b_3 & 0.0625 & 0      & 0      & 0      & 0      & 0      & 0.9375 \\
\end{array}
\]
The large diagonal entries reflect the fact that the microscopic strings are ordered in contiguous prefix-cylinder blocks. Off-diagonal entries occur at block boundaries. In particular, for the bottleneck state $q$,
\[
\Pcg(q,B) = \Pcg(q,b_1) = 0.015625 = \frac{1}{64}.
\]
Thus
\[
p_B(q)=\frac{1}{64}.
\]

The free-complexity values are computed using the prefix-length proxy $C_{\M}(x)=\ell(x)$. For the reactant basin,
\[
\Z(A;1) = 2^{-2}+2^{-3}+2^{-3} = \frac{1}{2},
\]
and therefore
\[
\Kfree(A;1) = -\log_2\left(\frac{1}{2}\right) = 1.
\]
For the bottleneck,
\[
\Z(\ddagger;1) = 2^{-4},
\]
so
\[
\Kfree(\ddagger;1) = 4.
\]
Hence
\[
\Delta\Kfree^\ddagger = \Kfree(\ddagger;1)-\Kfree(A;1) = 4-1 = 3.
\]

Because the bottleneck consists of a single state $q$, the transmission coefficient reduces to
\[
\kappa = p_B(q) = \frac{1}{64} = 0.015625.
\]
The stationary flux factorization predicts
\[
R_{A\to B} = \kappa 2^{-\Delta\Kfree^\ddagger} = \frac{1}{64}\cdot 2^{-3} = \frac{1}{64}\cdot\frac{1}{8} = \frac{1}{512} = 0.001953125.
\]
Direct evaluation of the canonical stationary flux gives the same value:
\[
\frac{\mu_1(q)p_B(q)}{\mu_1(A)} = 0.001953125.
\]
The empirical finite-trajectory estimate is
\[
R_{A\to B}^{\mathrm{emp}} \approx 0.00195312,
\]
which agrees with the exact value to the displayed precision.

\subsection{Interpretation}

This prefix-cylinder example is more informative than a direct fibre-size construction because the algorithmic weighting emerges from the coding structure of the representation rather than being assigned explicitly at the level of macrostate multiplicities. The algorithmic weighting is not imposed by explicitly setting
\[
|\Gamma_x|\propto 2^{-C_{\M}(x)}.
\]
Instead, it follows from the prefix-free representation itself: a shorter codeword leaves more hidden padding bits in a fixed-length microscopic string, and therefore defines a larger cylinder of microscopic states. Uniform reversible sampling of the microscopic cycle then projects to
\[
\hat\mu(x) \propto 2^{-\ell(x)}.
\]

The example is nevertheless still constructive. The prefix code, the fixed word length, the projection, and the cyclic ordering are deliberately chosen. Therefore the example should not be interpreted as a generic emergence theorem for arbitrary reversible systems. Its role is more modest but important: it provides an explicit reversible microscopic system in which algorithmic-canonical weights arise from a coding mechanism rather than from direct assignment of macrostate probabilities.

The example also illustrates the separation between the ensemble-geometric and dynamical components of the bottleneck flux. The exponential factor
\[
2^{-\Delta\Kfree^\ddagger} = 2^{-3}
\]
is determined entirely by the prefix-code free-complexity difference between the bottleneck and the reactant basin. The prefactor
\[
\kappa=p_B(q)=\frac{1}{64}
\]
is determined by the microscopic ordering and therefore by the dynamical probability of exiting the bottleneck toward the product basin.

The prefix-cylinder mechanism is closely related to the coding-theoretic intuition underlying algorithmic probability. In a prefix-free code, shorter descriptions generate larger cylinders of compatible binary strings, with cylinder sizes proportional to $2^{-\ell(x)}$ via Kraft's inequality. The construction above exploits this observation in a finite reversible setting: hidden microscopic padding degrees of freedom induce multiplicities proportional to prefix-code weights. Unlike universal algorithmic probability, however, the present construction does not invoke a universal prior or halting programs. Its role is merely to provide an explicit dynamical realization of algorithmic-canonical weights under a chosen representation \cite{Solomonoff1964,Levin1974,Tadaki2010}.

\section{Stationary Bottleneck Flux Factorization}

Having established $\Kfree$ as a computational log-partition potential and demonstrated that the underlying axioms are realizable in an explicit reversible model, we now derive the stationary bottleneck-flux factorization theorem. The result is a direct consequence of the stationary distribution and the definition of the coarse-grained transition kernel. It does not require any additional assumptions about the microscopic dynamics, such as detailed balance, Markovianity, or time scale separation. The theorem is therefore a purely statistical statement about the stationary flux through a bottleneck in a coarse-grained system. The result is analogous in form to transition-state theory, but it should be interpreted carefully. In the present finite-state setting, $R_{A\to B}$ is defined as a normalized stationary flux through the bottleneck $\ddagger$, weighted by the probability of subsequently moving toward the product basin.

It becomes a physical or computational transition rate per unit time only when the projected dynamics is given a time scale and when additional kinetic assumptions hold, such as metastability of the basins, rapid intra-basin equilibration, rare bottleneck crossings, and limited recrossing. Thus, the theorem below is best understood as a factorization of the statistical component of a reactive flux. The exponential term is determined by the algorithmic free-complexity difference between the bottleneck and the reactant basin, while the prefactor captures dynamical effects not specified by the stationary distribution alone.

% \begin{axiom}[Metastable Reactive Decomposition]
% The partition $\Omega=A\cup B\cup\ddagger$ is assumed to describe a metastable reactive decomposition: trajectories equilibrate rapidly within $A$ and $B$ relative to the time scale of crossings through $\ddagger$, and reactive transitions from $A$ to $B$ occur predominantly through $\ddagger$. Recrossing and non-Markovian effects are not assumed absent, but are absorbed into the coefficient $\kappa$.
% \end{axiom}

% For $x\in\ddagger$, define the forward bottleneck-to-product probability
% \[
% p_B(x) = \Pcg(x,B) = \sum_{y\in B}\Pcg(x,y).
% \]

\begin{theorem}[Bottleneck Flux Identity under Algorithmic-Canonical Stationarity]
Assume that the algorithmic canonical ensemble $\mu_\lambda$ is stationary for the coarse-grained dynamics. Define the normalized reactive flux from $A$ to $B$ through the bottleneck $\ddagger$ by
\[
R_{A\to B} = \frac{ \sum_{x\in\ddagger} \mu_\lambda(x)\,p_B(x) }{ \mu_\lambda(A) }.
\]
Then
\[
R_{A\to B} = \kappa \cdot 2^{-\lambda\Delta\Kfree^\ddagger},
\]
where
\[
\Delta\Kfree^\ddagger = \Kfree(\ddagger;\lambda)-\Kfree(A;\lambda)
\]
is the bottleneck-to-reactant free-complexity difference. When this quantity is positive, it may be interpreted as a free-complexity barrier. The dynamical transmission coefficient is
\[
\kappa = \frac{1}{\Z(\ddagger;\lambda)} \sum_{x\in\ddagger} p_B(x)\, 2^{-\lambda\Kctx{x}}.
\]
\end{theorem}

\begin{proof}
The probability of observing the system in a subset $S\subseteq\Omega$ under $\mu_\lambda$ is
\[
\mu_\lambda(S) = \frac{\Z(S;\lambda)}{\Z(\Omega;\lambda)}.
\]
The relative bottleneck-to-reactant statistical weight is therefore
\[
\rho_{\ddagger/A} = \frac{\mu_\lambda(\ddagger)}{\mu_\lambda(A)} = \frac{\Z(\ddagger;\lambda)}{\Z(A;\lambda)}.
\]
Using
\[
\Z(S;\lambda) = 2^{-\lambda\Kfree(S;\lambda)},
\]
we obtain
\[
\rho_{\ddagger/A} = 2^{-\lambda(\Kfree(\ddagger;\lambda)-\Kfree(A;\lambda))} = 2^{-\lambda\Delta\Kfree^\ddagger}.
\]

Now compute the normalized reactive flux:
\[
R_{A\to B} = \frac{ \sum_{x\in\ddagger}\mu_\lambda(x)p_B(x) }{ \mu_\lambda(A) }.
\]
Substituting
\[
\mu_\lambda(x) = \frac{2^{-\lambda\Kctx{x}}}{\Z(\Omega;\lambda)} 
\]
and
\[
\mu_\lambda(A) = \frac{\Z(A;\lambda)}{\Z(\Omega;\lambda)}
\]
gives
\[
R_{A\to B} = \frac{ \sum_{x\in\ddagger} p_B(x)2^{-\lambda\Kctx{x}} }{ \Z(A;\lambda) }.
\]
Multiplying and dividing by $\Z(\ddagger;\lambda)$ yields
\[
R_{A\to B} = \left[ \frac{1}{\Z(\ddagger;\lambda)} \sum_{x\in\ddagger} p_B(x)2^{-\lambda\Kctx{x}} \right] \frac{\Z(\ddagger;\lambda)}{\Z(A;\lambda)}.
\]
The first factor is $\kappa$, and the second factor is
\[
2^{-\lambda\Delta\Kfree^\ddagger}.
\]
Therefore
\[
R_{A\to B} = \kappa \cdot 2^{-\lambda\Delta\Kfree^\ddagger}.
\]
\end{proof}

\begin{corollary}[Bounds on the Transmission Coefficient]
The dynamical transmission coefficient satisfies
\[
0\leq \kappa\leq 1.
\]
\end{corollary}

\begin{proof}
For each $x\in\ddagger$, $p_B(x)=\Pcg(x,B)$ is a transition probability and hence
\[
0\leq p_B(x)\leq 1.
\]
Therefore
\[
0 \leq \sum_{x\in\ddagger}p_B(x)2^{-\lambda\Kctx{x}} \leq \sum_{x\in\ddagger}2^{-\lambda\Kctx{x}} = \Z(\ddagger;\lambda).
\]
Dividing by $\Z(\ddagger;\lambda)>0$ gives
\[
0\leq\kappa\leq1.
\]
\end{proof}

\begin{remark}[Free-Complexity Differences Need Not Be Positive]
The quantity $\Delta\Kfree^\ddagger$ is not guaranteed to be positive. Since $\Kfree$ contains both a minimum-complexity contribution and an entropic basin-size contribution, a large or algorithmically simple bottleneck can satisfy
\[
\Kfree(\ddagger;\lambda)<\Kfree(A;\lambda).
\]
In that case the exponential factor
\[
2^{-\lambda\Delta\Kfree^\ddagger}
\]
exceeds unity. This is not a contradiction: it means that the bottleneck has larger stationary algorithmic weight relative to the reactant basin. The term ``barrier'' should therefore be reserved for cases in which $\Delta\Kfree^\ddagger>0$, typically corresponding to metastable reactant basins separated from statistically suppressed transition regions.
\end{remark}

The result separates two contributions: the exponential free-complexity difference and the dynamical transmission coefficient. The former is ensemble-geometric; the latter depends on the induced coarse-grained dynamics and encodes forward crossing probabilities, recrossings, and other kinetic effects.

\subsection{Approximate Stationarity}

In empirical applications, the observed stationary distribution will rarely equal the ideal algorithmic canonical distribution exactly. The following elementary estimate shows that the flux factorization is stable under small distributional errors.

\begin{theorem}[Stability under Approximate Stationarity]
Let $\hat\mu$ be an empirical or approximate stationary distribution on $\Omega$, and define
\[
\hat R_{A\to B} = \frac{ \sum_{x\in\ddagger}\hat\mu(x)p_B(x) }{ \hat\mu(A) }.
\]
Let
\[
R_{A\to B} = \frac{ \sum_{x\in\ddagger}\mu_\lambda(x)p_B(x) }{ \mu_\lambda(A) }
\]
be the ideal algorithmic-canonical flux. Suppose
\[
\TV(\hat\mu,\mu_\lambda)\leq\varepsilon, \qquad \mu_\lambda(A)=a>0, \qquad 0\leq\varepsilon<a.
\]
Then
\[
|\hat R_{A\to B}-R_{A\to B}| \leq \frac{\varepsilon}{a-\varepsilon} + \frac{\varepsilon}{a(a-\varepsilon)}.
\]
Consequently, if the empirical stationary distribution is close to $\mu_\lambda$ and the reactant basin has non-negligible stationary weight, the ideal factorization gives a controlled approximation to the empirical normalized bottleneck flux.
\end{theorem}

\begin{proof}
Define
\[
N = \sum_{x\in\ddagger}\mu_\lambda(x)p_B(x), \qquad \hat N = \sum_{x\in\ddagger}\hat\mu(x)p_B(x).
\]
Since $0\leq p_B(x)\leq1$, the function $x\mapsto \mathbf{1}_{\ddagger}(x)p_B(x)$ is bounded between $0$ and $1$. Hence total variation gives
\[
|\hat N-N|\leq\varepsilon.
\]
Also,
\[
|\hat\mu(A)-\mu_\lambda(A)|\leq\varepsilon,
\]
so
\[
\hat\mu(A)\geq a-\varepsilon.
\]
Using $N\leq1$,
\[
\left| \frac{\hat N}{\hat\mu(A)} - \frac{N}{a} \right| \leq \frac{|\hat N-N|}{\hat\mu(A)} + N\left| \frac{1}{\hat\mu(A)} - \frac{1}{a} \right|.
\]
Therefore
\[
|\hat R_{A\to B}-R_{A\to B}| \leq \frac{\varepsilon}{a-\varepsilon} + \frac{\varepsilon}{a(a-\varepsilon)}.
\]
\end{proof}

\section{Addressing Uncomputability: Resource-Bounded Formalism}

Exact Kolmogorov complexity $K_{\U}(x\,|\,\M)$ is uncomputable. Therefore, direct empirical evaluation of the ideal theory is impossible without approximation. A principled computable replacement is time-bounded Kolmogorov complexity.

\begin{definition}[Time-Bounded Conditional Complexity]
Fix a universal prefix-free machine $U$, a modelling context $M$, a time bound $t \in \mathbb{N}$, and a program-length bound $L \in \mathbb{N}$.
Define
\[
K_U^{t,L}(x|M) = \min \{ |p| : |p|\le L,\; U(p,M)=x, \text{ and } U \text{ halts within } t \text{ steps} \}.
\]
If no such program exists, set
\[
K_U^{t,L}(x|M)=+\infty.
\]
Because there are only finitely many programs with length at most $L$, the quantity $K_U^{t,L}(x|M)$ is computable by exhaustive simulation.
\end{definition}

For fixed $L$, the quantity $K_U^{t,L}(x|M)$ is nonincreasing in $t$. For fixed $t$, it is nonincreasing in $L$. Under the usual limiting procedure in which first $t\to\infty$ and then $L\to\infty$, one recovers the ordinary conditional Kolmogorov complexity:
\[
K_U(x|M) = \inf_{t,L} K_U^{t,L}(x|M).
\]

The corresponding resource-bounded free complexity is
\[
K_{\mathrm{free}}^{t,L}(S;\lambda) = -\frac1\lambda \log_2 \sum_{x\in S} 2^{-\lambda K_U^{t,L}(x|M)}.
\]
Under monotone convergence of $K_U^{t,L}(x|M)$ to $K_U(x|M)$, the corresponding partition functions increase and $K_{\mathrm{free}}^{t,L}(S;\lambda)$ decreases toward the ideal $K_{\mathrm{free}}(S;\lambda)$.

In practical applications, one may use compression lengths as empirical, representation-dependent proxies for algorithmic complexity:
\[
K_{\U}(x\,|\,\M) \approx C_{\M}(x) = \mathrm{len}(\mathrm{compress}_{\M}(x)).
\]
Such quantities should not be interpreted as universal approximations to Kolmogorov complexity. A real compressor detects only the regularities for which it was designed or trained, and its output depends on finite-size effects, dictionaries, block structure, preprocessing, and the symbolic representation of the macrostates. Therefore, empirical use of $\Kfree^C$ should be accompanied by robustness checks across several compressors or coding schemes.

Using a computable proxy $C_{\M}(x)$ gives an empirical free complexity
\[
\Kfree^{C}(S;\lambda) = -\frac{1}{\lambda} \log_2 \sum_{x\in S} 2^{-\lambda C_{\M}(x)}.
\]
The predicted statistical component of the flux factorization can then be tested through
\[
\log_2 R_{A\to B} \approx \log_2\kappa - \lambda \Delta\Kfree^{C,\ddagger},
\]
provided that $\kappa$ can be estimated, controlled, or shown to vary slowly across the comparisons being made.

A practical validation protocol is as follows:
\begin{enumerate}
    \item Choose finite computational or data-driven systems for which transition statistics can be estimated.
    \item Define macrostates and bottleneck partitions in several plausible representations.
    \item Estimate $C_{\M}(x)$ using multiple compressors or coding schemes.
    \item Fit $\lambda$ on a subset of observed stationary occupancies or transition statistics.
    \item Test whether relative bottleneck fluxes are predicted out of sample.
    \item Check whether inferred trends persist under changes of representation and compressor.
\end{enumerate}

\section{Discussion and Open Programs}

The formalism above does not claim that every reversible computational system naturally produces an algorithmic canonical ensemble. Rather, it identifies the stationary-flux consequences of such an ensemble if it is invariant under the induced macroscopic dynamics.

The main unresolved issue is dynamical. For a finite reversible system, the microscopic map $F:\Gamma\to\Gamma$ decomposes $\Gamma$ into periodic orbits. The projected statistics on $\Omega$ therefore depend on the orbit structure of $F$, the coarse-graining $\Pi$, the initial distribution over microscopic states, and the conditional fibre measures $\eta_x$. Consequently, an algorithmic canonical stationary distribution cannot be expected for generic choices of $(\Gamma,F,\Pi)$.

A useful way to frame the problem is to ask when the coarse-graining converts microscopic orbit multiplicities into effective algorithmic accessibility weights. This viewpoint is loosely related to ideas from algorithmic statistics \cite{Gacs2001}, effective complexity \cite{GellMann1996}, and universal description-based probability
assignments \cite{Levin1974,Solomonoff1964}, and algorithmic information-theoretic approaches to thermodynamic structure \cite{Chaitin2009,Tadaki2010,Zurek1989}, although the present work does not assume any specific universal prior construction. Informally, if macrostates with shorter descriptions are reached by larger effective collections of microscopic histories, then stationary occupancies may correlate with
\[
2^{-\lambda K_{\U}(x\,|\,\M)}.
\]
Establishing this mechanism requires additional structure beyond reversibility alone.

\begin{conjecture}[Algorithmic Thermalization Conjecture]
There exist classes of reversible microscopic systems $(\Gamma,F)$ equipped with suitable lossy coarse-grainings $\Pi:\Gamma\to\Omega$ and modelling contexts $\M$ for which the induced macroscopic transition kernel $\Pcg$ admits an approximately algorithmic canonical stationary distribution,
\[
\mu_\lambda(x) \propto 2^{-\lambda K_{\U}(x\,|\,\M)},
\]
for some characteristic inverse algorithmic temperature $\lambda>0$.
Such systems are expected, if they exist, to require strong mixing at the microscopic level together with coarse-grainings that convert microscopic orbit structure into effective macroscopic accessibility weights.
\end{conjecture}

This conjecture is intentionally restricted. Generic chaotic or ergodic systems need not have invariant measures related to Kolmogorov complexity. The open problem is to identify structural conditions under which algorithmic canonical stationary measures arise naturally or approximately.

Several concrete open problems follow:
\begin{enumerate}
    \item Identify explicit reversible maps $F$ and lossy projections $\Pi$ for which the induced kernel $\Pcg$ has a stationary distribution close to
    \[
    \mu_\lambda(x)\propto 2^{-\lambda K_{\U}(x\,|\,\M)}.
    \]

    \item Determine whether approximate algorithmic canonical measures can arise from mixing dynamics combined with coarse-grainings that preferentially merge microscopic histories into simple macrostates.

    \item Quantify the error between an empirical stationary distribution $\hat\mu$ and the ideal algorithmic canonical form using divergences such as
    \[
    D_{\mathrm{KL}}(\hat\mu\,\|\,\mu_\lambda),
    \]
    total variation distance, or related information-geometric distances.

    \item Test whether compression-based free-complexity differences predict relative transition rates in finite computational systems, cellular automata, symbolic dynamical systems, or data-driven Markov-state models \cite{Pande2013}.

    \item Study the dependence of the inferred $\lambda$ and $\Delta\Kfree^\ddagger$ on the representation of macrostates and on the chosen computable complexity proxy.

    \item Construct explicit positive and negative toy examples showing when coarse-grained reversible dynamics do, or do not, produce approximately algorithmic stationary weights.
\end{enumerate}

\section{Conclusion}

We have introduced Algorithmic Free Complexity as a log-partition potential on finite computational state spaces:
\[
\Kfree(S;\lambda) = -\frac{1}{\lambda} \log_2 \sum_{x\in S} 2^{-\lambda K_{\U}(x\,|\,\M)}.
\]
This functional provides an information-theoretic analogue of free energy once algorithmic complexity replaces physical energy as the state-weighting quantity.

Under the assumption that the induced coarse-grained dynamics admit the corresponding algorithmic canonical ensemble as a stationary distribution, normalized bottleneck fluxes admit an Arrhenius-like factorization:
\[
R_{A\to B} = \kappa \cdot 2^{-\lambda\Delta\Kfree^\ddagger}.
\]
The free-complexity difference controls the exponential statistical component of the flux, while $\kappa$ captures system-specific dynamical transmission.

The log-partition construction and the bottleneck-flux factorization follow once the algorithmic canonical measure is assumed to be stationary. A central open problem is to identify dynamical conditions under which reversible microscopic systems generate algorithmic canonical measures after coarse-graining. This is formalized in the Algorithmic Thermalization Conjecture. One possible direction is a spectral theory of projected dynamics, in which the effective inverse temperature emerges from the relaxation spectrum of the coarse-grained evolution.

\section*{Acknowledgment}

During the preparation of this manuscript/study, the author used Microsoft Copilot, version 2.20260713.28.0, for the purposes of literature study, discussion, critical review, language improvement, and exploration of mathematical and conceptual aspects of the work. The author has reviewed and edited the output and takes full responsibility for the content of this publication.

\end{document}